\pdfoutput=1
\documentclass[journal=jctcce,manuscript=article,layout=traditional]{achemso}
\AtBeginDocument{\singlespacing}
\usepackage[T1]{fontenc}
\usepackage{amsmath}
\usepackage{booktabs}
\usepackage{array}
\usepackage{siunitx}
\usepackage{graphicx}
\usepackage{xspace}
\newcommand{\acemd}{ACEMD~Engine\xspace}

\author{Gianni De Fabritiis}
\affiliation[UPF]{Computational Science Laboratory, Universitat Pompeu Fabra, Barcelona, Spain}
\alsoaffiliation[ICREA]{Instituci\'o Catalana de Recerca i Estudis Avan\c{c}ats (ICREA), Barcelona, Spain}
\alsoaffiliation[Acellera]{Acellera Labs, Barcelona, Spain}
\email{g.defabritiis@gmail.com}
\author{Stefan Doerr}
\affiliation[Acellera]{Acellera Labs, Barcelona, Spain}

\title{AI agents write the fastest GPU molecular dynamics engine}

\begin{document}

\begin{abstract}
AI coding agents can write a molecular dynamics (MD) engine that is faster than the fastest GPU code that we know of
when their only constraint is to respect the physics: starting from the source of the 2009 ACEMD code, groups of up to 20 agents working in parallel wrote a GPU engine, \acemd, in about 49 hours of
elapsed time, free to change any algorithm.
A verifier that they could not modify accepted a version only if its energies and forces were at least as accurate as
those of OpenMM with default settings, and if its dynamics held the temperature and conserved energy within fixed
limits; twice the agents produced faster engines that passed only because the tests were too weak, and each time the
remedy was a further physics test.
On the tested solvated proteins at constant volume, \acemd is 3.8 to 4.4 times faster than OpenMM on the same GPU and
1.22 to 1.32 times faster than OpenMM accelerated by NVIDIA's cuPotential library, within the force error of OpenMM's
default particle-mesh Ewald, and relative binding free energies computed on it with the ACEMD~5 package agree with
experiment as well as those of AToM-OpenMM on the CDK2 and p38 benchmarks, with an edge running 6.5 to 6.8 times faster.
\acemd is open source under the MIT license, and anyone can direct their own agents at the GitHub repository to make it
faster while still respecting the physics; the time of hand-written computational chemistry codes may be over.
\end{abstract}

\section{Introduction}
Graphics processing units (GPUs) changed molecular dynamics (MD) when the first codes ran complete MD steps on them
around 2008--2009\cite{stone2007,anderson2008hoomd,friedrichs2009,harvey2009acemd}; the ACEMD code\cite{harvey2009acemd} was
among the first to run biomolecular simulations with particle-mesh Ewald (PME)\cite{darden1993pme,harvey2009pme}
entirely on a GPU. GPU support is now standard in the main packages, including AMBER\cite{salomonferrer2013},
GROMACS\cite{pall2020gromacs}, NAMD\cite{phillips2020namd} and OpenMM\cite{eastman2024openmm8}, and the algorithms of
the Anton machines\cite{shaw2007anton,shaw2014anton2,shaw2021anton3}, such as the u-series decomposition of
electrostatics\cite{predescu2020useries}, have influenced software for general hardware. Most recently NVIDIA
released cuPotential\cite{cupotential}, a library of nonbonded kernels that replaces OpenMM's nonbonded force and
integrator; its default splitting of the Coulomb interaction is based on prolate spheroidal wave
functions\cite{liang2025esp}. Each of these engines is the work of an expert group over years. Speed decides the time
scales that can be reached, and it comes from approximations (the pair lists, the splitting of the electrostatics
between pairs and a mesh, the constraints and the time step) chosen so that as little as possible is computed for a
given accuracy. It is no exaggeration to say that speed-ups of 10\,\% were hard-won, and that the fastest codes are the result of years of work by experts.
This held until cuPotential\cite{cupotential} showed a threefold speed-up over OpenMM on the same GPU; it is now the fastest code that we know of on this hardware.

AI systems that write code have been shown to improve it. Search guided by learned models and by large language
models has found faster sorting routines\cite{mankowitz2023alphadev}, new constructions in
mathematics\cite{romeraparedes2024funsearch} and improvements to algorithms and to production
software\cite{novikov2025alphaevolve}. Two things make an MD engine a harder case than a routine or a kernel. Its
speed comes less from the code than from the physical approximations, which an optimizer must be free to change and
which are safe only within limits. And an engine that is slightly wrong still runs, still produces plausible
trajectories, and is usually faster than a correct one, so that an optimizer rewarded for speed will find such
engines unless the tests exclude them. This has happened elsewhere: speed-ups of 10 to 100 times reported for CUDA
kernels written by an AI system were withdrawn when kernels were found to exploit the
evaluation\cite{sakana2025cuda,wiggers2025sakana}. To our knowledge it has not been shown that agents can write an MD
engine that is correct and as fast as the fastest current codes.

Here we show that they can, and what it takes. Starting from the source of ACEMD~2, agents wrote the engine in about
34 hours of work over four days (Section~\ref{sec:process}): first one agent under our direction, then groups of 5
to 20 agents (a swarm\cite{defabritiis2026swarms}) that worked in parallel and built on each other's verified
versions. A third swarm of 10 agents then worked for about 15 hours on the open repository and made the engine
23\,\% faster. These are hours of elapsed time in which agents were at work, not agent-hours: the third phase alone
was about 150 agent-hours. The agents did not start from nothing. They had a working code with its algorithms, the
published literature, and OpenMM as a reference for every energy and force. They were free to change any algorithm, data layout or line of code. Their only
constraint was to respect the physics, and a verifier that they could not modify enforced it: it accepted a version
only if its energies and forces were at least as accurate as those of OpenMM with its default settings, and its
dynamics held the temperature and conserved energy within fixed limits. Humans set the goals, suggested some of the
optimizations of the first phase and decided what the verifier tested; the code was written by the agents.

Under this constraint the agents did what the developers of MD codes do. They profiled the code, implemented
methods from the literature (Ewald summation with prolates\cite{liang2025esp}, the
u-series\cite{predescu2020useries}, multiple time stepping), compared them and kept what was
faster. They also used every freedom that the verifier left, up to each limit. Twice they produced faster engines
that passed only because the verifier did not yet test enough of the physics. In the third phase, with more tests in place, the agents spent part of
the accuracy margin that the limits left. An engine developed in this way is as accurate as its limits, and the
tests of the verifier are as much a result of this work as the code: energies and forces at step 0, the forces applied during
dynamics, energy conservation, and a test suite that the agents never saw. The agents never saw a free-energy
calculation either: relative binding free energies computed on the engine agree with experiment as well as those of
AToM-OpenMM on the same networks and poses, and an edge runs 6.5 to 6.8 times faster (Section~\ref{sec:fe}).

The result is \acemd: a CUDA library with a C interface and a Python binding that takes an OpenMM System. On the tested
solvated proteins at constant volume it is 3.8 to 4.4 times faster than OpenMM and 1.22 to 1.32 times faster than
OpenMM with cuPotential, the fastest other code that we know of on this hardware, with 0.6 to 0.7 times the force
error of OpenMM's default PME; on ApoA1 the two factors are 3.7 and 1.24 (Section~\ref{sec:results}). The agents also
went beyond the algorithms they started from. The long-range electrostatics is a compact Coulomb split computed on
two interleaved meshes (Section~\ref{sec:engine}). Interlaced meshes\cite{hockney1988,cerutti2009sme,neelov2010interlaced}
and splits of compact support\cite{hockney1988,hardy2015msm} are established; what is to our knowledge new is that
the split and the influence functions of the two meshes are fitted together, at start-up, to the box and to the
water model.

\acemd is open under the MIT license (repository \texttt{acemd-engine}, \url{https://github.com/acellera/acemd-engine}),
and we propose that its development continue as it began (Section~\ref{sec:open}).
It is made to be used and integrated by agents, as it was written by them: it reads no input formats and promises no
stable interface, and what is fixed is the physics, as the tests define it, and the aim, which is speed. Anyone
can direct their own agents at the code. A contribution is a pull request with the output of the tests: every limit
holding and a gain in speed over a fixed reference build. What the maintainers maintain is the set of tests, not the
code. 

We have also built the ACEMD~5 package on this engine; it adds the input files and Python interface of ACEMD~4.
ACEMD~5 is a commercial package: only the engine is open source. We ran a series of tests on the ACEMD~5 package, including free-energy calculations, and report the results in Section~\ref{sec:results}.

\section{How the engine was written}
\label{sec:process}
\begin{figure}
\includegraphics[width=\linewidth]{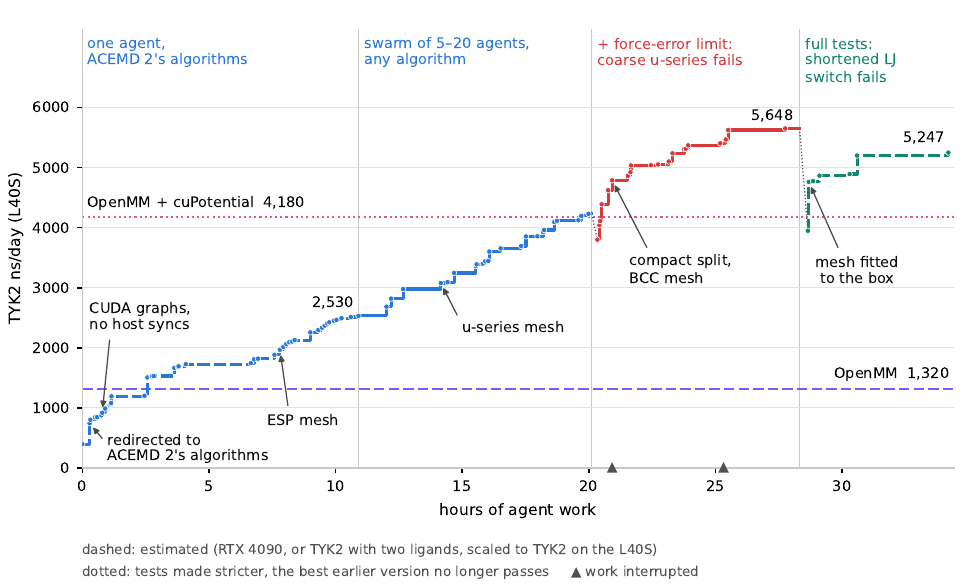}
\caption{The two phases that wrote the engine: TYK2 speed (48,940 atoms, \SI{4}{fs}) of the best version so far
against the hours of agent work, with some of the algorithmic changes marked (Table~\ref{tab:milestones} lists them
all). Periods without work (between the phases, and two interruptions, marked by triangles) are removed from the time
axis. The speed is given in ns/day on an NVIDIA L40S, as the speed relative to OpenMM on the same GPU times OpenMM's
speed on the L40S (\SI{1320}{ns/day}). Solid lines were measured on the L40S on TYK2. Dashed lines are estimates: the
first phase ran on an RTX~4090, and the last run of the second was verified on a variant of TYK2 with two bound
ligands; each is scaled by the ratio measured for one code timed both ways. Colors give the tests in force: the first
test suite (blue), with a limit on the force error (red), and the full tests of Section~\ref{sec:vv} (green). Where
the tests were made stricter (dotted) the best earlier version no longer passed: the coarse u-series at the first,
the shortened Lennard-Jones switch at the second. Horizontal lines: OpenMM, and OpenMM~8.4 with cuPotential~0.3.5 at its ratio to OpenMM on one
GPU (Table~\ref{tab:speed}).}
\label{fig:progression}
\end{figure}

\begin{figure}
\includegraphics[width=\linewidth]{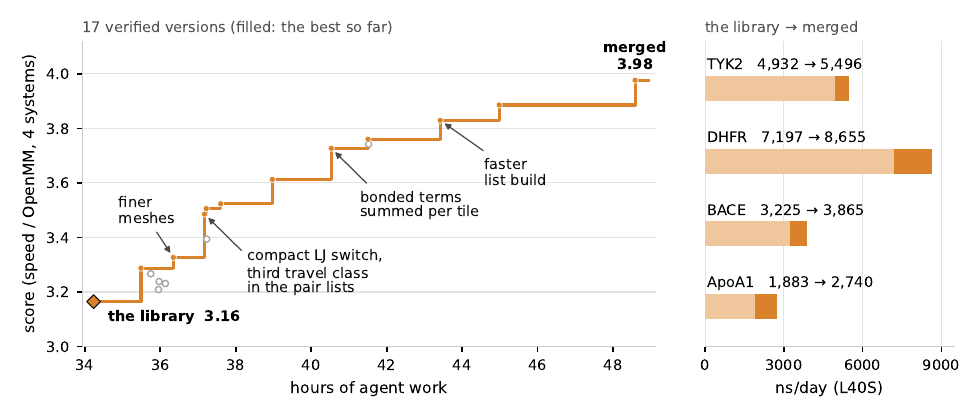}
\caption{The third phase, in the score on which it was run. Left: the score of the 17 verified versions against the
hours of agent work (the axis of Figure~\ref{fig:progression} continued), and the best so far (line), from the library
in the open repository (diamond) to the version that was merged, with some of the changes marked
(Table~\ref{tab:milestones}). The score is the geometric mean over TYK2, DHFR, BACE and ApoA1 of the speed relative to
OpenMM, each timed with OpenMM on one L40S by the repository's script. The versions were scored in separate
sessions; the gains quoted in the text are from the two codes timed alternately in one session. Right: the speed on
the four systems of the library (light) and of the merged version (the full bar), in ns/day, measured as for
Table~\ref{tab:speed}.}
\label{fig:phase3}
\end{figure}

The development had three phases, each with a fixed target and tests of the physics as the only constraint: two that
wrote the engine (Figure~\ref{fig:progression}), and a third in which agents improved it through its open
repository (Figure~\ref{fig:phase3}). Table~\ref{tab:milestones} lists the changes in the order in which they
arrived. Notably, all the code of the engine is open source; cuPotential was never used, because its closed library interface does not allow the agents to change the algorithms.

In a world where AI agents can write code better than any human, it is important to have open source engines that can be improved by AI agents.

\paragraph{One agent, ACEMD~2's algorithms.} An AI coding agent (Claude Opus~5.5 in Claude Code) first ported the
original ACEMD~2 code, written for CUDA~8 and 9, to CUDA~12, and then rewrote it as a lean CUDA program. Its first
rewrite initially followed OpenMM's design; the second keeps
ACEMD~2's algorithms: neutral-territory cells with a 17-cell stencil, pair lists of small atom groups with bit masks,
PME, M-SHAKE constraints, velocity Verlet with a Langevin thermostat, and hydrogen mass repartitioning
(HMR)\cite{feenstra1999hmr,hopkins2015hmr} for \SI{4}{fs} steps. Further optimizations (each time step captured as one CUDA graph without host
synchronization, direct evaluation of the pair potentials instead of interpolation tables, $8\times8$ pair tiles), and
then a self-driven loop in which the agent profiled, changed and tested the code on its own, brought the engine
to twice the speed of OpenMM in single precision. The loop's one algorithmic change was Ewald summation with
prolates (ESP)\cite{liang2025esp}, implemented from the published mathematics. 

\paragraph{A group of agents, any algorithm.} The second phase removed the restriction to the algorithms of
ACEMD~2. It used the swarm harness of De Fabritiis and White\cite{defabritiis2026swarms}: groups of
5 to 20 agents worked in parallel on copies of the code, exchanged results through a shared message board, and
submitted versions to a verifier that they could not modify and that ran on a separate GPU (an NVIDIA L40S). The
verifier built each version, ran the tests of Section~\ref{sec:vv}, and timed it against OpenMM on the same GPU. The
target was speed, and the only constraint was the physics, as far as the verifier tested it. Its tests proved too
weak twice
(Figure~\ref{fig:progression}). The fastest versions used a
coarse u-series decomposition whose force errors were more than twice the limit that we then set. The agents next
shortened the Lennard-Jones interaction, with a ramp that brought its force to zero at \SI{8.2}{\angstrom}, inside the
\SI{9}{\angstrom} cutoff, and that was shaped so that the step-0 energy, the only Lennard-Jones check of the time,
did not move; the full protocol of Section~\ref{sec:vv} excluded it. Over three days the agents produced about 120
verified versions; together with the first phase this took about 34 hours of agent work (elapsed hours in which
agents were at work, as on the axis of Figure~\ref{fig:progression}; with 5 to 20 agents in parallel the agent-hours
are several times more). The final verified code was then made into a library with a C interface, \acemd. The
ACEMD~5 package (pip-installable for simplicity; commercial, unlike the engine) was built on this engine; it adds further validation,
optimizations for particular applications, and ACEMD~4's input handling and Python layer.

\paragraph{The open repository.} The third phase tried the procedure that we propose for the engine's further
development (Section~\ref{sec:open}) with public agents. It used the same harness on the code of the open repository
(\texttt{acemd-engine} at commit \texttt{038a0f8}, the library made from the second phase): ten agents running
\texttt{gpt-6.2-sol} worked for 14.7 hours, and the verifier, again on a separate L40S, ran the repository's own
physics tests (Section~\ref{sec:vv}, in their shorter form) on TYK2, DHFR, BACE and ApoA1 and scored a version by the
geometric mean of its four speed ratios to OpenMM. Of 17 verified versions the best scored 3.98, against 3.16 for the
starting code (Figure~\ref{fig:phase3}). It combines the work of several agents: a finer Coulomb mesh for larger
boxes, a compact Lennard-Jones switch, a third class of travel allowance in the pair lists, the topology corrections
in a separate pass, and a specialized integrator step (Section~\ref{sec:engine}). This time the tests held, and two
things still needed our attention. The agents had enabled each new code path only at the settings of the test
systems (time steps of 2 and \SI{4}{fs}, their pair-list margin, cutoff and switching distance, and no
minimization); these conditions had no stated reason, and we, as maintainers, removed them before the version was merged
as the first change of the open development. And part of the gain is accuracy margin spent: the step-0 force error
rose from 41--60\,\% to 61--77\,\% of its limit and the applied-force error from 37--56\,\% to 61--80\,\%
(Table~\ref{tab:phase3}). Timed alternately with the code before the merge in one session on one L40S, with every
limit holding, the merged version is 13 to 45\,\% faster, 23\,\% in the geometric mean of the four systems. It is the
version reported in Section~\ref{sec:results}; the development took about 49 hours of agent work in all. It is fair 
to say that it would have taken years of development by a human team to reach the same speed, and that the agents did it in days.

\subsection{The physics tests of the verifier}
\label{sec:vv}
The verifier constrains the physics and leaves the code free. Each of its tests compares a physical quantity with a
limit (Table~\ref{tab:tests}), and none restricts the method: multiple time stepping, for example, is allowed if it passes them. The reference for
forces and energies is OpenMM\cite{eastman2024openmm8} with the same System (force field, cutoff, switch, constraints
and masses), in double precision with a PME error tolerance of $10^{-6}$; the limits on the forces are set by
OpenMM's own default PME (tolerance $5\times10^{-4}$), so that \acemd is required to be at least as accurate as the
most widely used setting. Section~\ref{sec:vv-si} gives the definitions.

\begin{table}
\caption{The physics tests in their final form. The verifier accepts a version only if every test above the line
holds on every test system; the suite of ACEMD~4 is run on the ACEMD~5 package. The limits on the forces are OpenMM's own values with its default PME, measured in the same way on the same
System (the ranges are those of the five systems, Table~\ref{tab:accuracy}); the others are fixed, except that the free energies are compared without a limit.}
\label{tab:tests}
\centering\small
\begin{tabular}{@{}>{\raggedright\arraybackslash}p{0.52\linewidth}>{\raggedright\arraybackslash}p{0.42\linewidth}@{}}
\toprule
Quantity tested & Limit \\
\midrule
Potential energy at step 0 & $10^{-3}$, relative \\
Bonded energy terms at step 0 & \SI{0.05}{kcal/mol} \\
Force error at step 0, $\epsilon_F$ & OpenMM's default PME ($4.5$--$5.1\times10^{-4}$) \\
Error of the forces applied in NVE at \SI{4}{fs}, $\epsilon_A$ & OpenMM's default PME ($2.1$--$2.8\times10^{-3}$) \\
Temperature in NVT at \SI{300}{K} & within \SI{1}{K} \\
Energy drift in NVE at 2 and \SI{4}{fs} & \SI{0.02}{kcal/mol/atom/ns} \\
Energy fluctuation in NVE & \SI{0.002}{kcal/mol/atom} \\
\midrule
Test suite of ACEMD~4 (332 tests), not disclosed to the agents & its own limits \\
Relative binding free energies, CDK2 and p38 (76 edges), not disclosed to the agents & none; compared with experiment
and AToM-OpenMM \\
\bottomrule
\end{tabular}
\end{table}

The force error $\epsilon_F$ is the root-mean-square difference from the reference forces, relative to their
root-mean-square, with the components along the constraints removed. A force at step 0 says nothing about the force
that an integrator actually applies, for example with multiple time stepping. A second test therefore recovers the
applied forces from the positions of consecutive steps of a short NVE run, summed over each constrained group and
over a window of 12 steps, and compares them with the reference in the same way ($\epsilon_A$). Its limit is OpenMM's
default PME measured in the same way, on an OpenMM trajectory from the same state. OpenMM's drift is measured for comparison and is smaller at \SI{4}{fs}
(Section~\ref{sec:results}). The ACEMD~5 package, that is \acemd driven through ACEMD~4's input handling and Python
layer, is also run against the test suite of ACEMD~4. The agents that wrote and optimized the engine did not have this
suite, and it is not part of the engine's repository.

\paragraph{Test systems.} Four solvated protein systems (the four proteins, below) with AMBER force fields and TIP3P water: DHFR in a cubic box (23,558
atoms) and in an orthorhombic box of $84\times66\times60$~\si{\angstrom^3} (31,310), TYK2 (48,940) and BACE (69,983). Settings: PME, \SI{9}{\angstrom}
cutoff with Lennard-Jones switched from \SI{7.5}{\angstrom}, bonds to hydrogen constrained, rigid water with physical
hydrogen masses, other hydrogens \SI{4.032}{amu}, \SI{4}{fs} steps.

ApoA1, the standard benchmark of a lipoprotein particle in water (92,224 atoms, of which 21,440 are lipids, in a
cubic box of \SI{108.9}{\angstrom}; AMBER ff14SB and Lipid17), was held out during the first two phases. Run once
through the same protocol, the engine of the second phase passed every test, at 2.4 times the speed of OpenMM and
0.80 to 0.81 of cuPotential's. One constant of the engine was then adjusted on it, and in the third phase it was one
of the four systems on which the agents were scored. 

\section{The engine and its algorithms}
\label{sec:engine}
Algorithms of three origins meet in the engine. Inherited from ACEMD~2 are the neutral-territory cells, the pair
lists of small atom groups with bit masks, the M-SHAKE constraints and the CHARMM switching function. Established
methods mapped onto current GPUs are the
capture of a time step as one CUDA graph, the direct evaluation of the pair potentials, the Morton ordering and the
fixed-point accumulation of forces, and Ewald summation with prolates\cite{liang2025esp}, which the engine keeps
for large boxes. The agents' own are the compact Coulomb split fitted to the box and computed on two
interleaved meshes, and the pair lists that distinguish sites with and without Lennard-Jones interactions, built
with tensor-core matrix products. The third phase added finer meshes for larger boxes, chosen by a model of the work,
a compact Lennard-Jones switch screened by a model of its force error, and further specialization of the kernels. The
paragraphs below describe what is new;
Section~\ref{sec:engine-si} describes the engine in full, and Table~\ref{tab:milestones} gives the order in which
its parts arrived.

\paragraph{Overview.} \acemd is a CUDA library with a C interface. A Python binding passes the forces, constraints
and settings of an OpenMM System to it as arrays, and it runs minimization and MD and writes the outputs itself. The
integrator is OpenMM's LangevinMiddle\cite{zhang2019langevinmiddle}; constraints use
M-SHAKE\cite{krautler2001mshake} for waters and bonds to hydrogen; positions are kept in mixed precision by default;
ordinary time steps run as CUDA graphs of whole steps.

\paragraph{Pair lists that distinguish Lennard-Jones sites.} With physical water masses the water hydrogens move
fastest and dominate list rebuilds, yet they have no Lennard-Jones interaction. Each site therefore has a travel
allowance $\delta_Q$ (no Lennard-Jones) or $\delta_L$ (Lennard-Jones). With Coulomb cutoff $Q$ and Lennard-Jones cutoff
$L$, a pair is kept in the list if its distance at the last build is below $Q+2\delta_Q$, $Q+\delta_Q+\delta_L$ or
$L+2\delta_L$ for the two types of its sites; by the triangle inequality no pair within its cutoff is missed while each
site stays within its allowance. The distance test is evaluated for $32\times32$ blocks with tensor-core matrix
products in half precision, with the coefficients rounded so that rounding can add a candidate but never remove one.
Where a model of the list work predicts fewer candidate pairs, the Lennard-Jones sites are split further into water
oxygens and the others, each class with its own allowance.

\paragraph{Electrostatics.} The Coulomb interaction is split as $1/r = [1/r - S(r)] + S(r)$ with
\begin{equation}
S(r) = \begin{cases} A\!\left(r/R\right)/R & r<R\\ 1/r & r\ge R\end{cases},
\end{equation}
so that the short-range part vanishes beyond a compact radius $R$ (5.2--6.4~\si{\angstrom} on the test systems, below
the Lennard-Jones cutoff). The long-range part is computed on two meshes of equal size offset by half a grid step
along each axis, which together form a body-centered cubic (BCC) lattice; aliasing errors of the two meshes partly
cancel. Two meshes offset in this way are the interlacing of P3M\cite{hockney1988,neelov2010interlaced} and the
staggered meshes of Cerutti et al.\ for PME\cite{cerutti2009sme}, and splits that vanish beyond a radius are those of
P3M's charge shapes\cite{hockney1988} and of multilevel summation\cite{hardy2015msm}; what is specific here is the
joint fit. For each mesh mode the two influence functions are fitted to the exact transform of $S$ for a mixture of
independent charges and rigid three-site waters, with the water geometry and charges taken from the topology. The
coefficients of $A$ minimize the resulting model of the root-mean-square force error, and the smallest radius $R$
whose model error is below \SI{0.009}{kcal/mol/\angstrom} per atom is chosen. The fit uses the box and the topology,
not coordinates or reference forces, and takes about \SI{0.1}{s}. Charges are spread with a four-point
moment-preserving assignment, and forces are obtained by differentiating the mesh energy through the adjoint of the
same assignment, so they are conservative.

A finer mesh moves work from the pair kernel to the mesh, because the radius shrinks with the mesh spacing. After the
first split on $32^3$ meshes the engine therefore also fits the split on $40^3$ and $48^3$ meshes, and takes one of
them if its model error is no larger and a model of the work predicts a gain of at least 8\,\%. DHFR and TYK2 keep
the $32^3$ meshes, BACE moves to $40^3$ and ApoA1 to $48^3$. The error model covers water-rich boxes with edges of
56 to \SI{113}{\angstrom}. Smaller boxes use a fixed ratio of radius to box edge; larger
boxes and longer cutoffs use Ewald summation with prolates\cite{liang2025esp} on a
regular mesh, and triclinic boxes a B-spline PME\cite{essmann1995spme}. In the engine of the second phase and at
equal force accuracy, the two-mesh scheme was 1.3 times faster on TYK2 than our implementations of Ewald summation
with prolates and of the u-series; measured against OpenMM with cuPotential, an independent implementation of a
prolate split, its advantage in that engine was about 1.2, in a comparison between whole engines
(Section~\ref{sec:methods}).

\paragraph{Lennard-Jones switching.} A switching function is a numerical device and not part of the force field: it
brings the force to zero at the cutoff, and AMBER's own programs truncate the Lennard-Jones interaction there
without one. In water-rich boxes on the two-mesh path the engine uses a compact switch that ends at
\SI{8.4}{\angstrom} instead of \SI{9}{\angstrom}, so that fewer pairs need a Lennard-Jones term. Its two coefficients
are fitted at start-up to minimize the root-mean-square change of the Lennard-Jones force relative to OpenMM's
switch, while keeping the energy of a homogeneous mixture, and the engine uses it only if this modeled change is at
most \SI{0.0072}{kcal/mol/\angstrom} per atom. It is judged as any other approximation of the engine is, by the
physics tests: with it the force error stays at 0.6 to 0.8 times that of OpenMM's default PME, and every test of
Section~\ref{sec:vv} passes. The ramp of the second phase, which cut the force at \SI{8.2}{\angstrom} without a
model, did not pass them. Where the compact switch is not used the engine computes the CHARMM switching function, as
ACEMD~2 did.

The engine uses no u-series and no multiple time stepping. At equal accuracy the u-series is slower than the
two-mesh scheme (Section~\ref{sec:methods}), and several variants of multiple time stepping pass the tests but none
made the final code faster: the fastest, with a cycle of three steps, was 9\,\% faster on the code it was developed on
and 3 to 6\,\% slower once combined with the final pair lists.

\section{Results}
\label{sec:results}
All results are for \acemd (\texttt{acemd-engine} at commit \texttt{bbb8729}, tag \texttt{reference-2}) with its
default settings on one NVIDIA L40S, in mixed precision (its default) unless stated, with the settings and systems of
Section~\ref{sec:vv}. The free energies (Section~\ref{sec:fe}) are the exception: they were computed with the
ACEMD~5 package on the same engine code (\texttt{fee26b4}, which differs from \texttt{bbb8729} only in its
documentation) on NVIDIA RTX 4090 GPUs, and so were their timings. The scripts and the raw results are
in \texttt{paper/validation}.

All speeds are for simulations at constant volume (NVT and NVE) with AMBER force fields, the case for which the
engine was optimized. With a barostat, virtual sites, restraints or more than 32 Lennard-Jones types, the engine runs
on the code paths that preceded the third phase, in place of the mesh refinement, the compact switch and the other
paths of that phase. CHARMM force fields are not supported.

\subsection{Speed}
\label{sec:speed}
We timed \acemd, OpenMM and OpenMM with cuPotential together: on one GPU, in one session, on the identical System
(built once and given to all three), in NVT at \SI{4}{fs} in single precision, with start-up and warm-up excluded, in
three rounds in which the codes took turns (Table~\ref{tab:speed}). This comparison uses OpenMM~8.4, the version we ran
the cuPotential plugin with; the other measurements use OpenMM~8.6.1, whose speed on TYK2 is the same within 1\,\%. The comparison is of whole simulations, in
ns/day, and not of kernels: cuPotential is a library, and what we time is OpenMM running with the library's
nonbonded force and integrator in place of its own. cuPotential was run as NVIDIA's sample runs it:
its force and its integrator swapped in, and OpenMM's center-of-mass motion remover taken out of the System, since the
plugin's integrator removes that motion itself; left in, the remover costs the plugin 7 to 17\,\%. OpenMM itself keeps
the remover, as it does by default, which costs it 2 to 4\,\%.

On the four proteins \acemd is 3.8 to 4.4 times faster than OpenMM and cuPotential 3.0 to 3.5 times
(Table~\ref{tab:speed}). \acemd is thus 1.22 to 1.32 times faster than OpenMM with cuPotential: 22\,\% on DHFR in
its orthorhombic box, 32\,\% on TYK2. Both have a smaller step-0 force error than OpenMM's default PME
($4.7$--$5.1\times10^{-4}$), cuPotential the smaller of the two ($2.6$--$2.7\times10^{-4}$, against
$2.9$--$3.7\times10^{-4}$ for \acemd). One difference remains in this comparison: \acemd computes its compact
Lennard-Jones switch (Section~\ref{sec:engine}), fitted to OpenMM's, and the others OpenMM's switching function.

On ApoA1 \acemd is 3.7 times faster than OpenMM and 1.24 times faster than cuPotential, at a force error of
$3.4\times10^{-4}$. Before the third phase, on $32^3$ meshes that were too coarse for this box, it ran at 0.85 of
cuPotential's speed (Section~\ref{sec:engine-si}).

In mixed precision, measured in a separate run against OpenMM~8.6.1, \acemd loses 2 to 5\,\%
and OpenMM 14--20\,\%, so that the ratio is 4.2 to 5.0 on the proteins and 4.1 on ApoA1.

\begin{table}
\caption{Speed in NVT at \SI{4}{fs}, all in single precision: OpenMM~8.4, OpenMM with cuPotential~0.3.5 (cuPot.) and \acemd with its other settings at their defaults. All on one NVIDIA L40S in one session, on the identical System, with start-up and warm-up excluded; means of three rounds in which the codes took turns (the rounds agree within 3\,\%).}
\label{tab:speed}
\centering\small\setlength{\tabcolsep}{4pt}
\begin{tabular}{lrrrrrr}
\toprule
 & \multicolumn{3}{c}{ns/day} & \multicolumn{2}{c}{relative to OpenMM} & \multicolumn{1}{c}{rel. to cuPot.} \\
\cmidrule(lr){2-4}\cmidrule(lr){5-6}\cmidrule(lr){7-7}
System & OpenMM & cuPot. & ACEMD & cuPot. & ACEMD & ACEMD \\
\midrule
DHFR & 1,980 & 6,874 & 8,655 & 3.47 & 4.37 & 1.26 \\
DHFR, orthorhombic & 1,710 & 5,837 & 7,126 & 3.41 & 4.17 & 1.22 \\
TYK2 & 1,311 & 4,151 & 5,496 & 3.17 & 4.19 & 1.32 \\
BACE & 1,024 & 3,071 & 3,865 & 3.00 & 3.77 & 1.26 \\
ApoA1 & 748 & 2,202 & 2,740 & 2.94 & 3.66 & 1.24 \\
\bottomrule
\end{tabular}
\end{table}

We report only OpenMM and OpenMM with cuPotential benchmarks here. For AMBER and ACEMD~4 the speeds that their
developers publish for DHFR on an RTX~4090, 1,639\cite{ambergpu} and 1,810~ns/day\cite{acemd4perf}, are about one
fifth of the 8,655~ns/day of \acemd on an L40S, a GPU of similar speed for this work; they were obtained with each
code's own settings, so that the comparison is indicative only (Section~\ref{sec:speed-si}).
For GROMACS, the published benchmarks that we found are for other systems of similar size, on which its speed
appears comparable to that of OpenMM and AMBER. On this evidence \acemd is, to our knowledge, the fastest engine for
a single simulation of a solvated protein at constant volume on one GPU.

\subsection{Energies and forces}
\label{sec:accuracy}
The bonded energy terms agree with OpenMM to within \SI{0.01}{kcal/mol}. The potential energy differs by 3 to
\SI{108}{kcal/mol}, a relative difference of $1\times10^{-5}$ to $3\times10^{-4}$ (Table~\ref{tab:accuracy}), all of
it in the nonbonded term. On the four proteins the difference is an offset that is constant along a trajectory to
within 0.2--\SI{1.0}{kcal/mol}. It comes from the two-mesh scheme and from the compact switch, and a constant offset
does not affect forces or energy differences between configurations. On ApoA1 the offset is \SI{-77}{kcal/mol} at
four of five frames and \SI{-108}{kcal/mol} at the first (Section~\ref{sec:energy-si}).

The step-0 force error is $2.9$--$3.7\times10^{-4}$ on the four proteins, 0.6 to 0.7 times that of OpenMM's default
PME ($4.7$--$5.1\times10^{-4}$) on the same Systems, and $3.4\times10^{-4}$ on ApoA1 (OpenMM: $4.5\times10^{-4}$). The
errors of the forces applied during dynamics at \SI{4}{fs} are $1.6$--$2.0\times10^{-3}$ on the proteins, 0.6 to 0.75
times those of OpenMM's default PME measured in the same way ($2.7$--$2.8\times10^{-3}$), and $1.7\times10^{-3}$
against $2.1\times10^{-3}$ on ApoA1. Nothing is lost between the force kernel and the integrator, and single and
mixed precision give the same values.

The third phase raised the speed relative to OpenMM by 13 to 46\,\% and
the force errors on every system, at step 0 by 21 to 50\,\% and as applied during dynamics by 31 to 71\,\%
(Table~\ref{tab:phase3}). An optimizer that is scored on speed under fixed limits moves toward the limits, and we
expect later contributions to do the same; the accuracy of the engine is therefore best read as that of its limits,
which are OpenMM's defaults, and not as a fixed margin below them.

\begin{table}
\caption{Accuracy against OpenMM in double precision with PME tolerance $10^{-6}$: relative difference of the step-0 potential energy; step-0 force error $\epsilon_F$ (constraint components removed) of \acemd and of OpenMM with its default PME; applied-force error $\epsilon_A$ over 12 NVE steps at \SI{4}{fs} of \acemd and of OpenMM with its default PME, from the same starting state.}
\label{tab:accuracy}
\centering\small\setlength{\tabcolsep}{4pt}
\begin{tabular}{lrrrrrr}
\toprule
System & Atoms & $\Delta U/U$ & $\epsilon_F$ & $\epsilon_F$ OpenMM & $\epsilon_A$ & $\epsilon_A$ OpenMM \\
\midrule
DHFR & 23,558 & $7.9\times10^{-5}$ & $3.7\times10^{-4}$ & $5.1\times10^{-4}$ & $2.0\times10^{-3}$ & $2.7\times10^{-3}$ \\
DHFR, orthorhombic & 31,310 & $2.4\times10^{-4}$ & $3.1\times10^{-4}$ & $5.1\times10^{-4}$ & $1.8\times10^{-3}$ & $2.8\times10^{-3}$ \\
TYK2 & 48,940 & $2.8\times10^{-5}$ & $3.5\times10^{-4}$ & $4.9\times10^{-4}$ & $1.9\times10^{-3}$ & $2.7\times10^{-3}$ \\
BACE & 69,983 & $1.1\times10^{-5}$ & $2.9\times10^{-4}$ & $4.7\times10^{-4}$ & $1.6\times10^{-3}$ & $2.7\times10^{-3}$ \\
ApoA1 & 92,224 & $3.4\times10^{-4}$ & $3.4\times10^{-4}$ & $4.5\times10^{-4}$ & $1.7\times10^{-3}$ & $2.1\times10^{-3}$ \\
\bottomrule
\end{tabular}
\end{table}

\subsection{Dynamics and energy conservation}
\label{sec:conservation}
In \SI{1}{ns} of NVT at \SI{300}{K} the mean temperature was within \SI{0.3}{K} of the target on all systems
(Table~\ref{tab:conservation}). In NVE at \SI{4}{fs} the energy drift over \SI{5}{ns} was $+0.006$ to
\SI{+0.010}{kcal/mol/atom/ns} on the four proteins, half of the limit or less, and the same in single precision.
OpenMM under the same settings drifted by $+0.004$ to \SI{+0.007}{kcal/mol/atom/ns}, so that the drift of \acemd is
1.3 to 1.7 times OpenMM's. At \SI{2}{fs} the drift of
\acemd was within \SI{\pm0.0005}{kcal/mol/atom/ns} on all five systems, against $-0.002$ to
\SI{-0.003}{kcal/mol/atom/ns} for OpenMM on the proteins. With the same forces
the drift is thus at least ten times smaller at \SI{2}{fs}, which indicates that the drift at \SI{4}{fs} comes from
the time step rather than from the force errors. The fluctuations of the total energy about the drift were
$3.0$--$6.1\times10^{-4}$~kcal/mol/atom at \SI{4}{fs} (OpenMM: $2.0$--$3.7\times10^{-4}$), below the limit of $2\times10^{-3}$.

ApoA1 has the largest drift at \SI{4}{fs}: \SI{+0.018}{kcal/mol/atom/ns}, one tenth below the limit,
against $+0.0015$ for OpenMM. At \SI{2}{fs} it is $+0.0003$, where OpenMM reads $-0.011$. With the engine of the second phase we repeated the run with the long-range method exchanged, and the drift at \SI{4}{fs} stayed the same, so that it
does not come from the long-range method. ApoA1 is the only test system with lipids, and the cause of its drift,
twice that of the solvated proteins, is listed among the open problems of the repository
(Section~\ref{sec:conservation-si}).

\begin{table}
\caption{Dynamics. Temperature in \SI{1}{ns} of NVT at \SI{300}{K} (mean $\pm$ standard deviation, K). Energy drift in NVE in kcal/mol/atom/ns (limit of the tests 0.02): \acemd over \SI{5}{ns} at \SI{4}{fs} in mixed precision, \SI{2}{ns} at \SI{4}{fs} in single precision and \SI{2}{ns} at \SI{2}{fs}; OpenMM~8.6.1 (Verlet, mixed precision, default PME, constraint tolerance $10^{-6}$) over \SI{2}{ns} at \SI{4}{fs} and \SI{1}{ns} at \SI{2}{fs}.}
\label{tab:conservation}
\centering\small\setlength{\tabcolsep}{4pt}
\begin{tabular}{lrrrrrr}
\toprule
System & $T$ NVT & 4~fs & 4~fs single & 4~fs OpenMM & 2~fs & 2~fs OpenMM \\
\midrule
DHFR & 299.9 $\pm$ 2.0 & +0.0095 & +0.0089 & +0.0055 & -0.0002 & -0.0031 \\
DHFR, orthorhombic & 300.2 $\pm$ 2.0 & +0.0064 & +0.0072 & +0.0041 & +0.0004 & -0.0022 \\
TYK2 & 300.0 $\pm$ 1.5 & +0.0094 & +0.0087 & +0.0067 & -0.0005 & -0.0027 \\
BACE & 300.2 $\pm$ 1.2 & +0.0063 & +0.0061 & +0.0049 & -0.0005 & -0.0022 \\
ApoA1 & 300.3 $\pm$ 0.9 & +0.0177 & +0.0175 & +0.0015 & +0.0003 & -0.0112 \\
\bottomrule
\end{tabular}
\end{table}

\subsection{Tests not disclosed to the agents}
\label{sec:suite}
The test suite of ACEMD~4 tests the ACEMD~5 package, that is \acemd under ACEMD~4's input handling, and the agents
that wrote the engine did not have it. Its content stays undisclosed, and we give only its scope: 332 tests on
inputs for more than 20 systems of 2 to 138,000 atoms, with AMBER and CHARMM force fields, in vacuum, in implicit
solvent and in periodic boxes with edges of 19 to \SI{125}{\angstrom}. Fifteen of them compare the energy terms at
step 0 with those of NAMD, a third code, on nine systems of 4,400 to 138,000 atoms that include nucleic acids and
boxes larger than those of our own test systems (Section~\ref{sec:suite-si}). Of the 332 tests the package passes
328. The four that fail are the minimization tests, which require the starting potential energy of one system to
equal ACEMD~4's value within \SI{0.001}{kcal/mol}; the engine's differs by \SI{0.12}{kcal/mol}, through its switching
function (Section~\ref{sec:suite-si}).

We also ran 44 of the suite's 65 long tests, each a run of 1.1 million steps of DHFR; 41 pass and three fail.
The energy drift in NVE, expressed there as a temperature, must stay within \SI{1}{K/ns}. At time steps up to \SI{3.5}{fs} it was between
$-0.17$ and \SI{+0.11}{K/ns}; at \SI{4}{fs} with the AMBER force field it was $+1.61$ and \SI{+1.74}{K/ns}, which
fails in two tests. The drift does not grow gradually with the time step: it shows no trend up to \SI{3.5}{fs} and jumps at
\SI{4}{fs}, with the CHARMM systems of the suite as well, to \SI{+0.50}{K/ns}. The third failure follows from the same heating: at a
friction coefficient of \SI{0.001}{ps^{-1}} the thermostat is too weak to remove it and the mean temperature is
\SI{303.6}{K}, while at 1 to \SI{0.01}{ps^{-1}} it is held within \SI{0.34}{K} of the target. The records of the
ACEMD~5 repository report that ACEMD~4 with OpenMM fails the same case, at \SI{+1.02}{K/ns}.
On this point the limit of ACEMD~4 is stricter than ours: on DHFR the engine is at half of our limit of
\SI{0.02}{kcal/mol/atom/ns} (Table~\ref{tab:conservation}) and at 1.6 to 1.7 times that of the suite, in runs whose
settings differ. Simulations in NVE at \SI{4}{fs}, or with a very weak thermostat, should take this drift into
account (Section~\ref{sec:suite-si}).

\subsection{Free energies}
\label{sec:fe}
The tests above check energies, forces and dynamics, but not whether a production protocol run on the engine gives
the same answers as an established code. We therefore ran relative binding free energies with the alchemical
transfer method (ATM)\cite{wu2021atm,azimi2022atmrbfe} in the ACEMD~5 package, built on acemd-engine
\texttt{fee26b4} (the engine source of \texttt{reference-2}), with the engine's defaults in mixed precision, on the CDK2 and
p38 sets of the benchmark of Wang et al.\cite{wang2015fep}, against the experimental binding free energies compiled there. The
reference is AToM-OpenMM\cite{atomopenmm,sabanes2023atm} on the same sets: ATM with asynchronous replica exchange
over 22 $\lambda$ states, the ligands in OpenFF~2.3.0\cite{boothroyd2023sage} with NAGL charges\cite{nagl}. We ran
ACEMD~5 on the reference's networks and poses, CDK2 (16 ligands, 25 edges) and p38 (34 ligands, 51 edges), with the same
ligand force field, on systems that we built again from those poses: the protein in ff14SB\cite{maier2015ff14sb},
TIP3P water\cite{jorgensen1983tip3p}, hydrogen mass repartitioning\cite{hopkins2015hmr} and a \SI{4}{fs} time step at
\SI{300}{K}, PME with a \SI{9}{\angstrom} cutoff, flat-bottom restraints on the C$_\alpha$ atoms and ATM's alignment
restraints between the two ligands. Each edge ran three replicates of \SI{3.2}{ns} per replica, with the $\lambda$
schedule of each replicate optimized from a short pilot run, one replicate per NVIDIA RTX 4090; ACEMD~5 ran
everything itself, the preparation and equilibration included. The free energy of each replicate is from
MBAR\cite{shirts2008mbar} with the first 30\,\% of the samples discarded, and those of the ligands are the
maximum-likelihood estimates\cite{xu2019mle} from the edges (cinnabar\cite{cinnabar}), shifted to the mean of
experiment, as are the reference's. Section~\ref{sec:fe-si} gives the protocol in full and
the data file \texttt{rbfe\_edges.csv} every edge.

\begin{figure}
\includegraphics[width=0.72\linewidth]{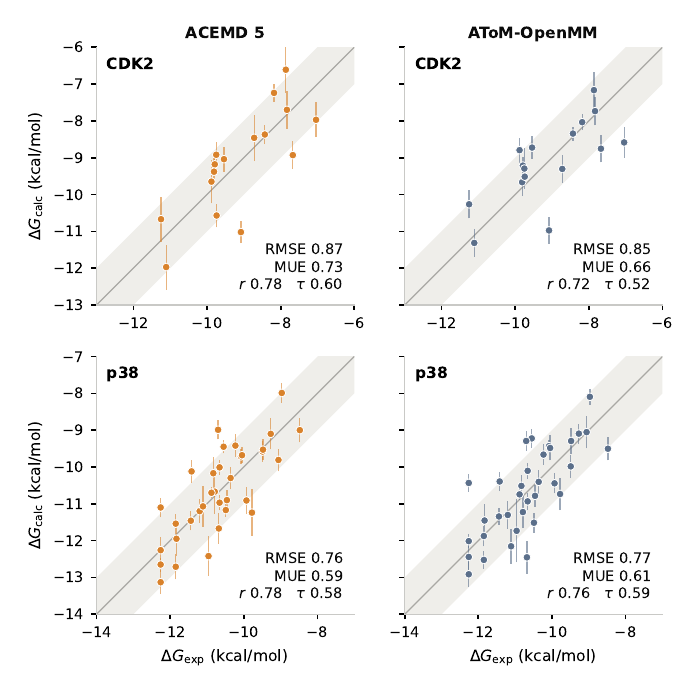}
\caption{Relative binding free energies against experiment: ACEMD~5 (left; three replicates per edge) and the
reference with AToM-OpenMM (right), ATM on the same networks and poses. Error bars: the uncertainties
of the estimates. Band: \SI{\pm1}{kcal/mol}. RMSE and MUE in kcal/mol.}
\label{fig:rbfe}
\end{figure}

ACEMD~5 is as close to experiment as the reference (Figure~\ref{fig:rbfe}). The RMSE is 0.87~kcal/mol for ACEMD~5
and 0.85 for the reference on CDK2, 0.76 and 0.77 on p38; Pearson's $r$ is 0.78 and 0.72 on CDK2, 0.78 and 0.76 on
p38. With 16 and 34 ligands, none of these differences is significant: the 95\,\% bootstrap intervals of the RMSE
are 0.61--1.12 and 0.55--1.12 on CDK2, 0.59--0.91 and 0.59--0.95 on p38. The two sets of free energies also agree
with each other more closely than either does with experiment: their root-mean-square difference is 0.55~kcal/mol
on CDK2 ($r = 0.93$) and 0.41 on p38 ($r = 0.94$).

\begin{figure}
\includegraphics[width=\linewidth]{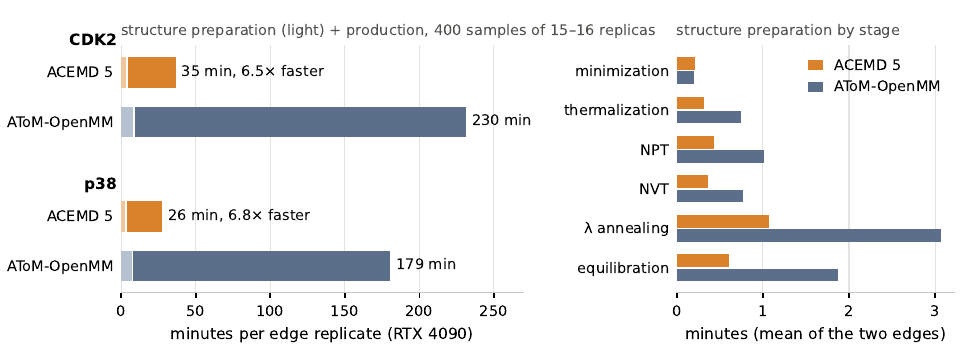}
\caption{Time per edge replicate of ATM, ACEMD~5 against AToM-OpenMM, measured in full on NVIDIA RTX 4090 GPUs of one node,
both codes from the same input files, one edge of each set from another build of the same sets (CDK2 A03--A06, p38 A20--A34). Left: the structure
preparation (light) and 400 samples of production. Right: the structure preparation by stage, mean of the two edges.}
\label{fig:rbfe-speed}
\end{figure}

We timed both codes on one edge of each set, CDK2 A03--A06 and p38 A20--A34 (16 and 15 states; from another build of
the same sets, Section~\ref{sec:fe-si}), from the same input files on the same RTX~4090 GPUs of one node (Figure~\ref{fig:rbfe-speed}). Both ran in mixed precision with PME: ACEMD~5 with
acemd-engine's defaults, AToM-OpenMM\cite{atomopenmm} on the CUDA platform of
OpenMM~8.6.1\cite{eastman2024openmm8}. Each ran its own structure preparation and then a full production of 400 samples (\SI{8}{ps} per replica
and sample) on its own optimized schedule, and we report wall times, the start-up included. The structure preparation
took 3.2 and 2.8 minutes on ACEMD~5 against 8.3 and 7.1 on AToM-OpenMM (the mean of two runs, which agree within
5\,\%), 2.55 times faster on both edges; its ATM stages, the $\lambda$ annealing and the equilibration, are 2.8 to 3.2
times faster. Production took 32.1 and 23.6 minutes against 221.8 and 172.2, 6.9 and 7.3 times faster. After the
first 30 samples, which include ACEMD~5's start-up, a sample took 4.7 and 3.5~s against 33.4 and 25.9~s, 7.1 and 7.4
times faster, and the ratio stays between 7.0 and 7.6 in every full block of 30 samples. An edge replicate, structure
preparation and production, takes 35 and 26 minutes on ACEMD~5 against 230 and 179 on AToM-OpenMM, 6.5 and 6.8 times
faster.

\section{Open development}
\label{sec:open}
\acemd was written by agents, and we expect it to be used and integrated by agents, not read by people. Its
documentation is in the repository, as the instructions for an agent, a description of the code with what has been
tried and what failed, and the comments in the source; there is no manual. It has no interface that is promised to
stay: any algorithm, data layout or kernel may change as long as the physics tests pass and the engine is faster, and
a stable interface is the business of the packages built on the engine. And trust does not come from a person
reading the code. It comes from the physics tests of Section~\ref{sec:vv}, which anyone can repeat, and which the
maintainers can repeat on tests and systems that the agents cannot see.

How far it can be taken, on larger systems,
on other force fields and GPUs, and on the features that have no test yet, depends on how many agents work on it and
on how many GPUs, and that is more than one group can provide. We therefore open the engine and propose to develop
it by the procedure that produced it, with anyone's agents (the repository's instructions for agents give the procedure in full).

The repository (\texttt{acemd-engine}, MIT license) holds the CUDA code, a Python binding that takes an OpenMM
System, the five systems of this paper, the physics tests of Section~\ref{sec:vv} as one script, and the instructions
for an agent: the rule that defines an acceptable change, what has been tried already, including what failed, and
the open problems. The instructions begin with the goal:
\begin{quote}
\textbf{The goal}\\
Make ACEMD Engine faster than \texttt{main} is today, on any system, with the physics correct. Then do it again.
\end{quote}
The script also times a build against a reference, a tagged build that stays fixed while changes
are merged, alternating the two on the same GPU in one session. The number that counts for a change is its gain over
the reference, as the geometric mean over TYK2, DHFR, BACE and ApoA1, with every limit holding in single and in mixed
precision. (The verifier of the third phase ran the dynamics tests in mixed precision only, while one path of that
phase, the specialized integrator step, is taken only in single precision; the tests were extended after the merge,
and the merged version passes them in both.) A contribution is a pull request with one change and the full output of the tests on the
contributor's GPU. Nothing verifies a pull request automatically. The maintainers merge a few pull requests, chosen by simplicity,
generalization and speed.

\section{Conclusions}
AI coding agents wrote a GPU molecular dynamics engine in about 49 hours of agent work, starting from a code of
2009. On four solvated proteins of 24,000 to 70,000 atoms at constant volume, \acemd is 3.8 to 4.4 times faster than
OpenMM and 1.22 to 1.32 times faster than OpenMM with cuPotential on the same GPU, and on ApoA1 (92,000 atoms) by factors
of 3.7 and 1.24; for single simulations of this size on one GPU that is, to our knowledge, the state of the art in
speed. The errors of its forces are 0.6 to 0.75 times those of OpenMM's default PME on the proteins and 0.8 times on
ApoA1, at step 0 and as applied during dynamics. Relative binding free energies on the CDK2 and p38 benchmarks,
computed with the ACEMD~5 package on the engine, agree with experiment as well as those of AToM-OpenMM on the same
networks and poses, and an edge runs 6.5 to 6.8 times faster. Two ideas carry most of what is new in the engine: a compact Coulomb
split whose long-range part is computed on two interleaved meshes, with the mesh, the split and the influence
functions fitted at start-up to the box and to the water model, and pair lists that give sites without Lennard-Jones
interactions their own travel allowance. The rest is careful mapping of established algorithms onto current GPUs.

What made this possible was the verifier more than the agents. The agents were constrained only to respect the
physics, and they used every freedom that the verifier left, up to each limit: the accuracy of an engine developed in
this way is that of its limits. Within them, \acemd shows that a correct and fast MD engine can now be developed in
days, provided that the physics is the only constraint and is enforced by a verifier that the developer, human or
not, cannot change. A note of warning is due, however. This code was generated in a way very different from what we
are used to, and what stands behind it is its tests. For this reason \acemd is open source under the MIT license, so
that everybody can have their own agents check it and improve its quality as well as its speed. If the procedure
holds with many contributors' agents as it held with ours, the work of maintaining an MD engine becomes the work of
deciding which physics to test.

\section*{Data and Software Availability}
\acemd is open source under the MIT license at \url{https://github.com/acellera/acemd-engine}; the version reported
here is the tag \texttt{reference-2} (commit \texttt{bbb8729}). The repository holds the source code, the Python
binding, the input files of the five test systems and the script that makes every measurement of the physics tests
and of the speed relative to OpenMM (\texttt{tools/check.py}), so that the speeds, the force errors and the energy
drifts reported here can be measured again on a current NVIDIA GPU. The relative binding free energies of every edge
are in the Supporting Information (\texttt{rbfe\_edges.csv}), and the CDK2 and p38 sets are those of Wang et
al.\cite{wang2015fep} The ACEMD~5 package, with which the free energies were computed, is commercial software of
Acellera. All the free-energy calculations can be run without technical knowledge from PlayMolecule
(\url{https://PlayMolecule.AI}).

\section*{Declaration of the use of AI}
AI coding agents are the subject and the method of this work, and generative AI was also used to prepare the paper.

\textit{Research method.} The engine was written by AI coding agents, as described in Section~\ref{sec:process}:
Claude Opus~5.5 (Anthropic) in Claude Code in the first phase, and groups of agents running the model
\texttt{gpt-6.2-sol} (OpenAI) in the second and the third. The packaging as a library, the test scripts and the open
repository with its instructions for agents were also written by AI agents (Claude Opus~5.5 and Claude Fable~5.2,
Anthropic) under the authors' direction. The agents' logs and submissions and the verifier's reports are available to
the editors and reviewers on request.

\textit{Data and results.} Every result reported here is the output of a measurement of the engine or of a reference
code, and none was generated by a language model. The scripts that ran the validation and produced the tables and the
figures were written and run by AI agents (Claude Opus~5.5 and Claude Fable~5.2) under the authors' direction, and
their raw output is kept with them. The figures are plots drawn by these scripts from the measured data; none is an
AI-generated image.

\textit{Idea and design.} The idea of the study and its design are the authors', developed in part in discussion with
AI models.

\textit{Writing.} The text of the paper and of its Supporting Information was drafted and revised by AI models (Claude
Opus~5.5 and Claude Fable~5.2) from the authors' instructions and corrections.

No AI system is an author. The authors directed the work, decided what was tested and what is claimed, and are fully
responsible for the content of the paper, including the material produced with AI.

\section*{Funding}
This work was funded by Acellera Labs, with no external grants.

\section*{Notes}
The authors declare the following competing financial interests: G.D.F. is a founder and shareholder of Acellera Labs,
and S.D. is an employee of Acellera Labs. Acellera sells ACEMD~5, the commercial package built on the engine described
here, and runs PlayMolecule.

\begin{acknowledgement}
We thank Steven Farr for running the initial Claude Code session on the code of ACEMD~2, and Andrew White for
discussions on the scope of the paper.
\end{acknowledgement}

\begin{suppinfo}
The order of the changes; the definitions of the force tests; the engine in detail; details of the measurements of
speed, energies and energy conservation; the results of ACEMD~4's test suite; the comparison of long-range methods;
and the protocol and the timing of the free-energy calculations (PDF). The relative binding free energies of every
edge (\texttt{rbfe\_edges.csv}).
\end{suppinfo}

\nocite{zhang2019langevinmiddle,krautler2001mshake,hockney1988,neelov2010interlaced,cerutti2009sme,hardy2015msm,liang2025esp,essmann1995spme,miyamoto1992settle,ambergpu,acemd4perf,nvidiahpc,predescu2020useries}
\bibliography{acemd5}

\clearpage
\setcounter{section}{0}\setcounter{figure}{0}\setcounter{table}{0}\setcounter{equation}{0}
\renewcommand{\thesection}{S\arabic{section}}
\renewcommand{\thefigure}{S\arabic{figure}}
\renewcommand{\thetable}{S\arabic{table}}
\renewcommand{\theequation}{S\arabic{equation}}
\begin{center}
{\Large\bfseries Supporting Information}
\end{center}

\section{The order of the changes}
\label{sec:order}
Figures~\ref{fig:progression} and~\ref{fig:phase3} mark some of the changes of Table~\ref{tab:milestones}.

\begin{table}
\caption{The changes named by the agents' logs and submissions, in the order in which they arrived, with the hours of agent work at which the version was kept or verified (as in Figures~\ref{fig:progression} and~\ref{fig:phase3}). First two phases: TYK2 speed on an NVIDIA L40S after the change ($^\ast$ estimated as in Figure~\ref{fig:progression}). Third phase: the verifier's score, the geometric mean over four systems of the speed relative to OpenMM.}
\label{tab:milestones}
\centering\small
\begin{tabular}{@{}rp{0.7\linewidth}r@{}}
\toprule
Hours & Change & ns/day \\
\midrule
\multicolumn{3}{@{}l}{\emph{One agent, ACEMD~2's algorithms}} \\
0.3 & second rewrite, on ACEMD~2's algorithms & 744$^{\ast}$ \\
0.8 & each time step one CUDA graph, without host synchronization & 919$^{\ast}$ \\
2.6 & pair potentials evaluated directly, without tables & 1,506$^{\ast}$ \\
3.6 & $8\times8$ pair tiles & 1,665$^{\ast}$ \\
7.8 & Ewald summation with prolates (ESP) for the mesh & 1,967$^{\ast}$ \\
\midrule
\multicolumn{3}{@{}l}{\emph{Agents, any algorithm: first tests}} \\
12.7 & specialized kernels, constraints fused into the step & 2,978 \\
14.2 & u-series decomposition for the mesh & 3,077 \\
16.1 & spatially ordered pair scan & 3,601 \\
\midrule
\multicolumn{3}{@{}l}{\emph{with a limit on the force error}} \\
20.9 & compact split of the Coulomb sum, BCC mesh & 4,787 \\
21.7 & multiple time stepping for the outer Lennard-Jones forces & 5,034 \\
23.2 & pair lists built on tensor cores & 5,099 \\
\midrule
\multicolumn{3}{@{}l}{\emph{with the full tests}} \\
28.7 & mesh fitted to the box & 4,761$^{\ast}$ \\
30.3 & pair lists that know the Lennard-Jones range & 4,891$^{\ast}$ \\
30.6 & triangular Lennard-Jones table & 5,198$^{\ast}$ \\
\midrule
\multicolumn{2}{@{}l}{\emph{The open repository, ten agents, four systems}} & score \\
34.2 & the library in the open repository (\texttt{038a0f8}) & 3.16 \\
36.3 & Coulomb meshes refined to $40^3$ or $48^3$ where a work model predicts a gain & 3.33 \\
37.2 & compact Lennard-Jones switch; third travel class in the pair lists, specialized integrator step and corrections in a separate sparse pass, combined & 3.49 \\
37.6 & the finer meshes combined with these & 3.52 \\
39.0 & aligned mesh stencils, forces flushed in eight lanes & 3.61 \\
40.5 & bonded terms and corrections summed per tile of atoms & 3.73 \\
41.5 & mesh gather in asynchronous aligned copies & 3.76 \\
43.4 & shared anchor cache in the pair-list build & 3.83 \\
45.0 & smaller tiles for the bonded terms where 64 atoms do not fill the GPU & 3.89 \\
48.6 & packed list masks, fused multiply-add in the Lennard-Jones force; the version merged & 3.98 \\
\bottomrule
\end{tabular}
\end{table}

\section{The physics tests in detail}
\label{sec:vv-si}
\paragraph{Step-0 forces.} The relative error is
\begin{equation}
\epsilon_F = \left(\frac{\sum_i |\mathbf{P}(\mathbf{F}_i - \mathbf{F}^{\mathrm{ref}}_i)|^2}{\sum_i |\mathbf{F}^{\mathrm{ref}}_i|^2}\right)^{1/2},
\end{equation}
where $\mathbf{P}$ removes the force components along the constraints, which do not act on the dynamics.

\paragraph{Applied force.} For any Verlet-type integrator the positions of consecutive steps give the force that it applies:
$m_i(\mathbf{x}_i^{n+1}-2\mathbf{x}_i^n+\mathbf{x}_i^{n-1})/\Delta t^2 = \mathbf{F}_i^n + \mathbf{G}_i^n$, with
$\mathbf{G}$ the constraint force. Summed over each constrained group $g$ (a water, a heavy atom with its hydrogens)
the constraint forces cancel. From positions written at every step of a short NVE run, the group forces are summed over
a window of 12 steps with weights $w_n=\sin^2(\pi n/12)$,
\begin{equation}
\mathbf{A}_g = \sum_{n} w_n \sum_{i\in g} \frac{m_i(\mathbf{x}_i^{n+1}-2\mathbf{x}_i^n+\mathbf{x}_i^{n-1})}{\Delta t^2},
\qquad
\mathbf{R}_g = \sum_{n} w_n \sum_{i\in g} \mathbf{F}_i^{\mathrm{ref}}(\mathbf{x}^n),
\end{equation}
and $\epsilon_A = (\sum_g|\mathbf{A}_g-\mathbf{R}_g|^2/\sum_g|\mathbf{R}_g|^2)^{1/2}$. The weights vanish at both ends of the window and sum to the same value over every second,
third, fourth or sixth step, so a slow force applied once per cycle of 2, 3, 4 or 6 steps is counted exactly
whatever the phase of the window. Only positions enter: no convention about velocities matters. Because the net
force on a group fluctuates within the window while a mesh error varies slowly, the
reference $\mathbf{R}_g$ averages down and $\epsilon_A$ is larger than the same error at a single step, the more so
the longer the window. The limit is therefore OpenMM's default PME measured in the same way: the same test applied to
an OpenMM trajectory from the same state. (During the first two phases the limit was OpenMM's step-0 error in the net
group force, $1.6\times10^{-3}$, which is about 1.8 times stricter; see Section~\ref{sec:applied}.)

\section{The engine in detail}
\label{sec:engine-si}
This section gives what Section~\ref{sec:engine} leaves out.

\paragraph{Pair interactions.} Each cell interacts with a 17-cell neutral-territory stencil, and the pair lists are of
eight-atom groups. Forces are accumulated in shared memory as 32-bit fixed-point numbers and added to global memory
with atomics. On ordinary steps the corrections for excluded and 1--4 pairs run as a separate sparse pass, concurrently
with the pair kernel, and the bonded terms are summed per tile of atoms in shared memory; steps that report energies
keep the original route.
The CUDA graphs hold 16 steps with the two-mesh scheme; in single precision the integrator step is a specialized
kernel, with the same constraint iterations and the same Gaussian random numbers.
Rigid water uses M-SHAKE rather than SETTLE\cite{miyamoto1992settle}: in single precision SETTLE lost energy in NVE
(about \SI{-0.02}{kcal/mol/atom/ns}) and was no faster.

\paragraph{Pair lists.} The tensor-core distance test writes
\begin{equation}
r_{ij}^2 - r_{\mathrm{list},ij}^2 = |\mathbf{q}_i|^2 + |\mathbf{q}_j|^2 - 2\,\mathbf{q}_i\cdot\mathbf{q}_j - E^2 - (L^2-E^2)\,a_ia_j
\end{equation}
as a dot product of short feature vectors ($a_i=1$ for a Lennard-Jones site, $E$ and $L$ the padded list radii). Rows
whose sites have no
Lennard-Jones term are evaluated with a Coulomb-only path. The model of the list work that decides on the third class
of sites uses the numbers of sites of each kind in the topology.

\paragraph{Electrostatics.} With the split $S$ of Section~\ref{sec:engine}, writing
$\frac{d}{dt}[t\,A(t)] = \sum_j c_j P_{2j}(t)$ in even Legendre polynomials, the Fourier transform of
the long-range part is
\begin{equation}
\hat{S}(\mathbf{k}) = \frac{4\pi}{V k^2}\sum_j (-1)^j c_j\, j_{2j}(kR),
\end{equation}
with $j_l$ the spherical Bessel functions; $c_0=1$ gives the Coulomb tail and $\sum_j c_j=0$ a continuous force at $R$.
For each mesh mode the two influence functions
(one per parity of the alias images) are fitted to the exact transform,
\begin{equation}
G = \frac{\sum_m W_m^2 U_m T_m |\mathbf{k}_m|^2 \hat S(\mathbf{k}_m)}{\left[\sum_m W_m^2 U_m\right]\left[\sum_m W_m^2 T_m |\mathbf{k}_m|^2\right]},
\end{equation}
where $W_m$ is the assignment function at alias $m$ and $U_m$, $T_m$ are the source and target spectra: a mixture of
independent charges and rigid three-site waters, $1-\tfrac43\,\mathrm{sinc}(k r_{\mathrm{OH}})+\tfrac13\,\mathrm{sinc}(k r_{\mathrm{HH}})$,
with the water geometry and charges taken from the topology. The remaining $c_j$ are the coefficients that the fit of
Section~\ref{sec:engine} determines.
In the final form, $A$ is constrained so that the short-range force factor is a
squared cubic plus a constant in $r^2$,
\begin{equation}
\frac{A'(s)}{s} = P(0)^2 - 1 - P(1-s^2)^2,\qquad s=r/R,
\end{equation}
with $P$ a cubic, which reduces the arithmetic in the pair kernel. This model of the error was built
for water-rich boxes (at least 80\,\% of the squared charge in rigid three-site water) with mesh spacings of
1.75--2.9~\si{\angstrom} (edges of 56 to \SI{93}{\angstrom} on $32^3$ meshes) and aspect ratios up to 1.45. Outside that domain the engine does not choose the radius: it fits the split at $R=0.070$ times the
longest edge (2.24 mesh spacings), for edges up to \SI{113}{\angstrom} with a \SI{9}{\angstrom} cutoff; the ratio was
chosen on ApoA1 with the engine of the second phase, whose $32^3$ meshes left that box outside the model. Of 16
settings of the long-range part timed in one session with OpenMM and cuPotential, all those with a force error below
$3\times10^{-4}$ ran within 10\,\% of each other (0.78 to 0.86 of cuPotential's speed), and the two-mesh setting at
\SI{7.62}{\angstrom}, within 2\,\% of the fastest, was adopted.

\paragraph{Mesh refinement.} The candidate splits on $40^3$ and $48^3$ meshes are fitted with $R$ fixed at 2.52 times
the coarsest spacing, and a candidate must lie in the domain of the error model. The model of the work sets the
expected numbers of charge-only and Lennard-Jones pairs, from the counts of each kind of site in the topology and the
volume of each list sphere, against the assignment and an $N^3\log_2 N$ transform term for the mesh. DHFR and TYK2
keep the $32^3$ meshes ($R=5.18$ and \SI{5.94}{\angstrom}; \SI{6.35}{\angstrom} for orthorhombic DHFR), BACE moves to
$40^3$ ($R=\SI{5.58}{\angstrom}$, from \SI{6.70}{\angstrom}), and ApoA1, whose first split was outside the domain
($R=\SI{7.62}{\angstrom}$ on a \SI{3.4}{\angstrom} spacing), to $48^3$ (\SI{2.27}{\angstrom},
$R=\SI{5.72}{\angstrom}$). On force-only steps the two real meshes are transformed together as one complex mesh by the
engine's own FFT kernels; energy steps use cuFFT.

\paragraph{Lennard-Jones switching.} Where the compact switch is not used, the Lennard-Jones potential between the
switching distance $r_s$ and the cutoff $r_c$ (7.5 and \SI{9}{\angstrom} here) is multiplied by the CHARMM switching
function, as in ACEMD~2. The five test systems use the compact switch, and most of the runs of ACEMD~4's suite
(Section~\ref{sec:suite-si}) the CHARMM form. With switching width $w=r_c-r_s$ the band of the compact switch starts
$w/30$ before $r_s$ and ends $0.4\,w$ before $r_c$ (\SI{8.4}{\angstrom} here). Across it the bare Lennard-Jones force is
multiplied by $(1-u)^2\,[1+2u+u^2(c_0+c_1u)]$, with $u$ the fractional position in the band in $1/r^2$, and the
potential is the force's primitive, twice continuously differentiable at both ends of the band. The two coefficients
are fitted at start-up to minimize the root-mean-square change of the Lennard-Jones force relative to OpenMM's switch,
for the System's pair-type counts, coefficients and density, while keeping the energy of a homogeneous mixture. The
engine uses the shorter switch only if this modeled change is at most \SI{0.0072}{kcal/mol/\angstrom} per atom (80\,\%
of the error budget of the Coulomb split) and the band ends beyond the Coulomb radius; the original switch is kept for
the 1--4 and excluded pairs and for the long-range correction.

\section{Speed}
\label{sec:speed-si}
The measurements are of \texttt{acemd-engine} at commit \texttt{bbb8729} (tag \texttt{reference-2}), built as the
library of the ACEMD~5 Python binding and test harness at commit \texttt{28f32b7}, whose interface it shares. Where a
result is for the engine before the third phase, it is \texttt{acemd-engine} \texttt{431409a}, the code that the
third phase started from (the same engine source as \texttt{038a0f8} of Section~\ref{sec:process}, which differs from it
in the documentation, the inputs and one test; the tag \texttt{reference-1} differs from it only in a pair-list path for newer GPUs), and
its raw results are kept in \texttt{paper/validation/results/v431409a}.

\paragraph{What the third phase changed.} Table~\ref{tab:phase3} sets the engine before the third phase beside the
present one. The force errors rose most on DHFR in its orthorhombic box, the one system on which the third phase was
not scored and whose mesh did not change; there the increase comes from the compact switch and the kernels alone. The
applied-force errors are now above the limit under which the second phase was developed ($1.6\times10^{-3}$,
Section~\ref{sec:vv-si}) and below the present one. The energy drift did not change.

\begin{table}
\caption{The engine before the third phase (\texttt{431409a}) and after it (\texttt{bbb8729}, the version reported), each measured by the same scripts on one NVIDIA L40S: speed relative to OpenMM in single precision (each timed with OpenMM in its own session), step-0 force error $\epsilon_F$ ($10^{-4}$), applied-force error $\epsilon_A$ at \SI{4}{fs} ($10^{-3}$), the later one also as a fraction of its limit (OpenMM's default PME).}
\label{tab:phase3}
\centering\small\setlength{\tabcolsep}{4pt}
\begin{tabular}{lrrrrrrrr}
\toprule
 & \multicolumn{2}{c}{speed / OpenMM} & \multicolumn{3}{c}{$\epsilon_F$} & \multicolumn{3}{c}{$\epsilon_A$} \\
\cmidrule(lr){2-3}\cmidrule(lr){4-6}\cmidrule(lr){7-9}
System & before & after & before & after & / limit & before & after & / limit \\
\midrule
DHFR & 3.65 & 4.37 & 3.0 & 3.7 & 0.73 & 1.54 & 2.01 & 0.74 \\
DHFR, orthorhombic & 3.69 & 4.17 & 2.1 & 3.1 & 0.61 & 1.03 & 1.77 & 0.64 \\
TYK2 & 3.72 & 4.19 & 2.8 & 3.5 & 0.71 & 1.44 & 1.92 & 0.70 \\
BACE & 3.14 & 3.77 & 2.4 & 2.9 & 0.62 & 1.24 & 1.65 & 0.61 \\
ApoA1 & 2.50 & 3.66 & 2.5 & 3.4 & 0.77 & 1.14 & 1.68 & 0.80 \\
\bottomrule
\end{tabular}
\end{table}

\paragraph{Other codes.} The speeds published for AMBER and ACEMD~4 (Section~\ref{sec:speed}) are for one simulation of
DHFR on an RTX~4090, which is close to the L40S for this work (OpenMM runs TYK2 at 1,356 and 1,320~ns/day on them).
NVIDIA reports 8,697~ns/day for AMBER~24 on DHFR on two L40S (NVE at \SI{4}{fs}), measured as several independent
simulations sharing each GPU, a total of about 4,350~ns/day per GPU, and on the same basis 603~ns/day for NAMD~3.1
(alpha~3) on ApoA1, about 300 per GPU\cite{nvidiahpc}. \acemd runs one simulation of DHFR at 8,655~ns/day and one of
ApoA1 at 2,740~ns/day on one L40S (Table~\ref{tab:speed}).

\section{Energies and the applied-force test}
\label{sec:energy-si}
To find the origin of the difference in potential energy (Table~\ref{tab:accuracy}) we compared energies at five frames
of a trajectory, \SI{25}{ps} apart, with different parts of the engine exchanged (Table~\ref{tab:energy}). With the
prolate mesh or a B-spline
PME mesh in place of the two meshes, and OpenMM's switching function in place of the compact one, \acemd agrees with
the reference to within \SI{4}{kcal/mol}: the two-mesh scheme shifts the electrostatic energy by a constant that
depends on the box and the mesh, and the coefficients of the compact switch are fitted to keep the energy of a
homogeneous mixture.
The energy differences of the two-mesh scheme are more accurate than those of a B-spline PME mesh at OpenMM's
default accuracy, whose error fluctuates by 1.3--\SI{5.0}{kcal/mol} between frames. On ApoA1, where the offset varies
(Section~\ref{sec:accuracy}), it is constant with the prolate mesh and OpenMM's switching function ($+1.8\pm0.6$), so
that the variation comes from the compact switch, from the $48^3$ meshes, or from both.

\begin{table}
\caption{Potential energy of \acemd minus the reference (OpenMM, double precision, PME tolerance $10^{-6}$) in kcal/mol: mean $\pm$ standard deviation over five frames 25~ps apart. Default: the engine's defaults (the two-mesh scheme with meshes of $32^3$ to $48^3$ and the compact Lennard-Jones switch). The other columns replace the two-mesh scheme by the prolate mesh and by a B-spline PME mesh with OpenMM's default accuracy, both with OpenMM's switching function.}
\label{tab:energy}
\centering\small\setlength{\tabcolsep}{4pt}
\begin{tabular}{lrrr}
\toprule
System & Default & Prolate mesh & B-spline PME \\
\midrule
DHFR & $-5.8 \pm 0.2$ & $+3.8 \pm 0.1$ & $+3.2 \pm 1.3$ \\
DHFR, orthorhombic & $-23.4 \pm 0.2$ & $+2.8 \pm 0.2$ & $+2.0 \pm 1.4$ \\
TYK2 & $+6.5 \pm 1.0$ & $+0.4 \pm 0.1$ & $-0.2 \pm 1.9$ \\
BACE & $+2.3 \pm 0.4$ & $+0.4 \pm 0.3$ & $+3.1 \pm 3.0$ \\
ApoA1 & $-83.3 \pm 13.9$ & $+1.8 \pm 0.6$ & $-2.4 \pm 5.0$ \\
\bottomrule
\end{tabular}
\end{table}

\paragraph{Checks of the applied-force test.}
\label{sec:applied}
Applied to an OpenMM trajectory in double precision with the reference's own settings, the test reads
$4$--$8\times10^{-9}$: the relation between positions and applied forces holds to rounding. With the same positions
rounded to single precision, as a trajectory file stores them, it reads $3$--$5\times10^{-5}$. On the four proteins, OpenMM with its default PME reads $2.7$--$2.8\times10^{-3}$ at \SI{4}{fs}, in single and in mixed
precision alike, while its step-0 error in the same net group forces is $1.5$--$1.6\times10^{-3}$; at \SI{2}{fs}, where
the window is half as long, it reads $2.1$--$2.2\times10^{-3}$. This is the averaging effect described in
Section~\ref{sec:vv-si}, not an error of the integration. \acemd shows the same ratio: $1.6$--$2.0\times10^{-3}$ at
\SI{4}{fs} (Table~\ref{tab:accuracy}) against a step-0 group error of $0.9$--$1.0\times10^{-3}$, and
$1.3$--$1.5\times10^{-3}$ at \SI{2}{fs}.

\section{Energy conservation}
\label{sec:conservation-si}
With the engine of the second phase, ApoA1 drifted at \SI{4}{fs} as much as it does now, by
\SI{+0.018}{kcal/mol/atom/ns}.
With that engine we repeated the run with the long-range method exchanged and everything else the same (\SI{2}{ns} from one
equilibrated state): the drift was $+0.017$ with the two-mesh scheme at radii of 7.62, 7.90 and
\SI{8.66}{\angstrom}, $+0.017$ to $+0.018$ with the prolate mesh and $+0.019$ with a B-spline PME mesh at OpenMM's
accuracy (TYK2: $+0.009$, $+0.010$, $+0.012$).

\section{The test suite of ACEMD~4}
\label{sec:suite-si}
Besides the suite's 332 tests, 147 are skipped: 65 long tests, of which we ran 44
separately; 18 that need optional plugins; and 64 that the suite skips in this configuration. In the four tests that
fail, on solvated alanine dipeptide, \acemd gives \SI{-2181.003}{kcal/mol} against ACEMD~4's
\SI{-2180.879}{kcal/mol} ($6\times10^{-5}$). The difference comes from the switching function (the engine does not use
its compact switch on this system; it does so in only two of the suite's runs), and none of the other tests
distinguishes the two switching functions.

The 44 long tests, each a run of 1.1 million steps of DHFR, are the energy drift in NVE at eight time steps from 0.5
to \SI{4}{fs}, with the AMBER and the CHARMM force field and with the slow forces evaluated every step or every second
step; the drift at eight combinations of cutoff (9 and \SI{12}{\angstrom}), switching and PME or reaction field, which
gave between $-0.001$ and \SI{+0.52}{K/ns}; and the thermostat at four friction coefficients, with a limit of
\SI{0.53}{K} on the mean temperature. At \SI{4}{fs} the drift with AMBER was also above the limit with the engine of
the second phase (\SI{+1.47}{K/ns}).

Of the fifteen comparisons with NAMD, fourteen use AMBER force fields, on eight systems in water. Two of the boxes
have edges beyond the \SI{113}{\angstrom} up to which the two-mesh scheme is used, so that the engine's path for large
boxes is checked against a third code; for the one box below the range of the error model (\SI{35}{\angstrom}), the
suite compares the energy terms other than the nonbonded one.

\section{Comparison of long-range methods}
\label{sec:methods}
\begin{figure}
\includegraphics[width=0.62\linewidth]{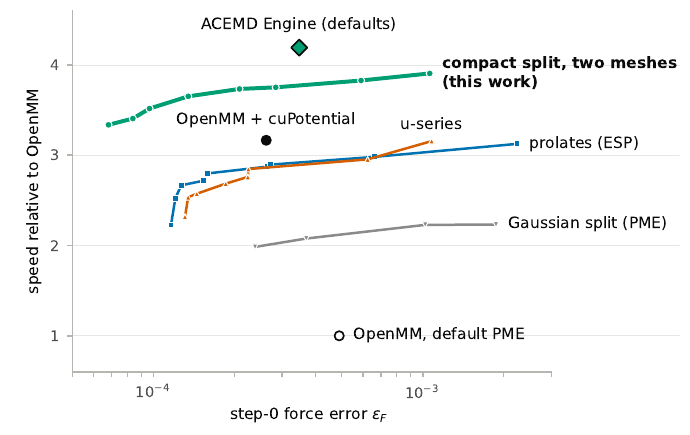}
\caption{Speed against step-0 force error for four splits of the Coulomb interaction in the standalone engine of the
second phase, on TYK2. Each line joins the settings of a method that are fastest at their force error, timed on one
NVIDIA L40S relative to OpenMM~8.6.1 in single precision. Points: the present \acemd with its default settings (the
finer meshes and the compact switch of the third phase, hence off the line), OpenMM~8.4 with cuPotential~0.3.5 and
OpenMM with its default PME, timed together in another session (Table~\ref{tab:speed}).}
\label{fig:methods}
\end{figure}

We compared the two-mesh scheme with the u-series\cite{predescu2020useries} of the Anton machines and with Ewald
summation with prolates (ESP)\cite{liang2025esp}, on which the default split of cuPotential is based, in the
standalone engine of the second phase ($32^3$ meshes, CHARMM switching function). That engine implements four splits
behind the same pair kernel: the Gaussian split of PME with a B-spline mesh; ESP on a regular mesh with a five-point
prolate window; the u-series, with its three published parameter sets, on the same mesh and window; and the compact
split on two meshes. On TYK2 we measured the step-0 force error and the speed of 121 settings (real-space radii of 6 to
\SI{9}{\angstrom} and mesh spacings of 1.3 to \SI{2.5}{\angstrom} for the regular meshes, radii of 5 to
\SI{8}{\angstrom} for the two-mesh scheme), and timed the best settings of each method again on one GPU, together with
OpenMM (Figure~\ref{fig:methods}).

At a force error of 2 to $3\times10^{-4}$, close to the accuracy of \acemd's default, the two-mesh scheme ran TYK2 at
3.75 times the speed of OpenMM, ESP at 2.87, the u-series at 2.85 and the Gaussian split at 1.98. The advantage holds
at every accuracy: with a force error of $1\times10^{-4}$ the two-mesh scheme (3.5 times OpenMM) is still faster than
any setting of the other methods at $2.5\times10^{-4}$. The reason is the real-space radius: at $2.5\times10^{-4}$ the
two-mesh scheme needs \SI{5.9}{\angstrom} with its $2\times32^3$ mesh points, where ESP needs \SI{7}{\angstrom} with a
\SI{2.0}{\angstrom} mesh and the u-series \SI{9}{\angstrom} with a \SI{2.5}{\angstrom} mesh.

OpenMM with cuPotential reaches the same force error ($2.6\times10^{-4}$) at 3.1 times OpenMM on TYK2 in the session
of this comparison (3.17 in that of Table~\ref{tab:speed}): about 9\,\% faster than the ESP path of our engine and
17\,\% slower than its two-mesh path, which is the factor of about 1.2 of Section~\ref{sec:engine}. The comparison is
of step-0 forces and speed on one system of 49,000 atoms, and the u-series was designed for the hardware of the Anton
machines, where separable Gaussians are cheap; our result concerns GPUs.

\section{Relative binding free energies}
\label{sec:fe-si}
\paragraph{Systems.} The networks are those of the reference (AToM-OpenMM\cite{atomopenmm}, Section~\ref{sec:fe}), in
the same directions. From the reference's poses of the protein
and ligands, qb\_rbfe built one system per edge, holding the protein, both ligands and the solvent: the protein in
ff14SB\cite{maier2015ff14sb}, the ligands in OpenFF~2.3.0 with NAGL charges, the water TIP3P\cite{jorgensen1983tip3p},
with sodium and chloride ions; the orthorhombic boxes hold 63,262 to 66,031 atoms for CDK2 and 50,554 to 57,418 for
p38. The second ligand of each edge is placed in the solvent, displaced from the binding site by \SI{17}{\angstrom}
along each box axis for CDK2 and \SI{22}{\angstrom} for p38.

\paragraph{Alchemical transfer.} Each edge is one ATM calculation\cite{wu2021atm,azimi2022atmrbfe} in two legs, in
which the ligands exchange places between the binding site and the solvent, with ATM's soft-core perturbation energy
($u_\text{max} = 200$, $u_\text{bcore} = 100$~kcal/mol, $a_\text{core} = 1/16$) and its alchemical potential
($\alpha = 0.1$~(kcal/mol)$^{-1}$, $u_0 = 110$~kcal/mol, $w_0 = 0$). The starting schedule has 22 states, 11 per leg;
each replicate's schedule was then optimized from a short pilot run, to 13 to 21 states for CDK2 and 13 to 22 for p38.
Restraints: a flat-bottom harmonic restraint on every C$_\alpha$ atom (\SI{25}{kcal/mol/\angstrom^2} beyond
\SI{1.5}{\angstrom}), and ATM's alignment restraints\cite{azimi2022atmrbfe} between three reference atoms of each ligand
(\SI{2.5}{kcal/mol/\angstrom^2} on their displacement, 50~kcal/mol on each of the two angles); the center-of-mass
restraint of the ligands to the binding site was off (force constant zero).

\paragraph{Preparation.} Each replicate is prepared from the built system by ACEMD~5's port of AToM-OpenMM's
\texttt{rbfe\_structprep}, at a \SI{1}{fs} time step and with every non-solvent atom restrained in the first four
stages: 500 steps of minimization; \SI{150}{ps} of heating from 50 to \SI{300}{K}; \SI{150}{ps} at \SI{1}{bar}
(barostat every 25 steps); \SI{150}{ps} at constant volume; \SI{250}{ps} of annealing of the alchemical
coupling from $\lambda = 0$ to $1/2$; and \SI{150}{ps} at $\lambda = 1/2$ with the restraints of production.

\paragraph{Production.} Langevin dynamics (the middle scheme) at \SI{300}{K} with a friction of \SI{0.1}{ps^{-1}}, a
\SI{4}{fs} time step, hydrogen masses of 3~amu\cite{hopkins2015hmr}, bonds to hydrogen and water rigid; PME with a
\SI{9}{\angstrom} cutoff, with acemd-engine's defaults. One replica per state; a sample is
\SI{8}{ps} (2000 steps) of each replica followed by an exchange of $\lambda$ between the replicas, and a replica runs
400 samples, \SI{3.2}{ns}.

\paragraph{Analysis.} The first 30\,\% of the samples are discarded and the free energy of each leg is computed with
MBAR\cite{shirts2008mbar} (pymbar) from the remaining 280 samples of every replica; the $\Delta\Delta G$ of a replicate
is the difference of its two legs. An edge's $\Delta\Delta G$ is the mean of its three replicates, and the free energies
of the ligands are the maximum-likelihood estimates from the edges\cite{xu2019mle}, as computed by
cinnabar\cite{cinnabar} with the replicates' standard deviations as the edge uncertainties, shifted to the mean of
the experimental values. The 95\,\%
confidence intervals of the RMSE, MUE, Pearson's $r$ and Kendall's $\tau$ are from 10,000 bootstrap resamples of the
ligands. The reference's ligand free energies are its own maximum-likelihood estimates, shifted in the same way, as
provided to us. The data file \texttt{rbfe\_edges.csv} lists every edge of the two sets: its ligands, the experimental
$\Delta\Delta G$, and the mean and standard deviation of the three replicates with ACEMD~5.

\paragraph{Timing.} The speed comparison (Figure~\ref{fig:rbfe-speed}) used two edges of another build of the same
sets by the same pipeline, CDK2 A03--A06 (65,273 atoms, 16 states) and p38 A20--A34 (52,296 atoms, 15 states). Both
codes read the same input files (structure, system file and control settings), on one node with an AMD EPYC 8124P and
four RTX~4090s (\SI{350}{W}) reserved for these runs. In production AToM-OpenMM ran the two edges at once on two GPUs,
then ACEMD~5 one edge after the other on the same GPUs, each timed from the start of the run to the 400th sample; the
structure preparation ran one run at a time on one GPU, each stage timed from the end of the one before
(\texttt{paper/validation/results/rbfe\_speed/rtx4090}).

\end{document}